\documentclass[preprint,12pt]{elsarticle}

\usepackage{latexsym,amsfonts,amssymb,amsthm,amsmath,graphics,mathtools,comment,cancel, esint}  
\usepackage{soul}  
\usepackage{algorithm,algorithmic}  
\usepackage{ marvosym }
\usepackage{ marvosym }
\usepackage{circuitikz}

\usepackage{empheq}
\usepackage{cases}
\usepackage{titlesec}
\titleformat*{\section}{\large\bfseries}

\usepackage{tikz}
\usetikzlibrary{arrows,shapes}
\usetikzlibrary{decorations.pathmorphing}
\usetikzlibrary{calc}
\usetikzlibrary{decorations.pathreplacing,calligraphy}
\usetikzlibrary{arrows.meta,positioning,calc}

\usepackage[hidelinks]{hyperref}

\usepackage{enumitem}  
\usepackage[margin = 1in]{geometry}
\usepackage[title,titletoc]{appendix}
\usepackage{datetime2}
\usepackage{color}
\definecolor{darkblue}{rgb}{0.0,0.0,0.3}
\hypersetup{colorlinks,breaklinks,
            linkcolor=blue,urlcolor=blue,
            anchorcolor=darkblue,citecolor=darkblue}

\usepackage{csquotes}

\usepackage{xcolor}
\usepackage{listings}
\definecolor{codegreen}{rgb}{0,0.6,0}
\definecolor{codegray}{rgb}{0.5,0.5,0.5}
\definecolor{codepurple}{rgb}{0.58,0,0.82}
\definecolor{backcolour}{rgb}{0.95,0.95,0.92}

\lstdefinestyle{mystyle}{
    commentstyle=\color{codegreen},
    keywordstyle=\color{magenta},
    numberstyle=\tiny\color{codegray},
    stringstyle=\color{codepurple},
    basicstyle=\ttfamily\footnotesize,
    breakatwhitespace=false,         
    breaklines=true,                 
    captionpos=b,                    
    keepspaces=true,                 
    numbers=left,                    
    numbersep=5pt,                  
    showspaces=false,                
    showstringspaces=false,
    showtabs=false,                  
    tabsize=2
}
\usepackage{titlecaps}
\Addlcwords{the to  and of his her  for with}

\newtheorem{customtheoreminner}{Theorem}
\newenvironment{customtheorem}[1]
  {\renewcommand{\thecustomtheoreminner}{#1}%
   \customtheoreminner}
  {\endcustomtheoreminner}
  
\theoremstyle{plain}
\newtheorem{theorem}{Theorem}[section]
\newtheorem{lemma}[theorem]{Lemma}

\newtheorem{corollary}[theorem]{Corollary}

\theoremstyle{definition}
\newtheorem{definition}{Definition}

\theoremstyle{remark}
\newtheorem{remark}{Remark}[section]

\newtheoremstyle{exercise-style}
  {\topsep}
  {\topsep}
  {}
  {}
  {\itshape}
  {}
  {.5em}
  {\thmname{#1}\thmnumber{ #2}\thmnote{ (#3)}.}
\theoremstyle{exercise-style}

\newcommand{\R}{\mathbb{R}}
\newcommand{\C}{\mathbb{C}}
\newcommand{\N}{\mathbb{N}}
\newcommand{\Z}{\mathbb{Z}}
\newcommand{\D}{\mathbb{D}}

\journal{Advances in Applied Mathematics}

\begin{document}

\begin{frontmatter}

\title{The Extended Analog Computer Can Generate Every Analytic Function}

\author[aff1]{Cecily Bartsch\corref{cor1}}
\ead{cjbartsch@wisc.edu}

\cortext[cor1]{Corresponding author}

\affiliation[aff1]{
    organization={Department of Mathematics, University of Wisconsin--Madison},
    addressline={Van Vleck Hall, 480 Lincoln Drive},
    city={Madison},
    postcode={53706},
    state={Wisconsin},
    country={USA}
}

\begin{abstract}
    Analog models of computation have recently attracted renewed interest, driven in part by the potential advantages of computational models that more closely reflect the continuous dynamics of the physical processes underlying their implementation. Rubel's Extended Analog Computer (EAC), introduced in 1993, extends the classical models, which are governed by ordinary differential equations, by admitting operations defined through partial differential equations. Whether the EAC can generate every real-analytic function has remained an open question since its introduction. We prove that it can: every real-analytic function on an open subset of $\mathbb{R}^d$ can be generated by the EAC. However, this universality comes at the cost of severe instability: arbitrarily small perturbations of the settings of the machine can produce drastically different outputs.
\end{abstract}


\end{frontmatter}

\section{Introduction}

Computational paradigms inspired by natural phenomena have been studied since the early twentieth century, both those that take inspiration from nature for their architecture (artificial neural networks, for example, originated as models of the human nervous system \cite{McCulloch1943}), and those that employ natural materials (e.g., slime molds \cite{Adamatzky2014Slime}, or other biological materials) to compute. However, although the underlying natural processes are often modeled by continuous dynamics, their corresponding implementation by computer typically uses discrete time steps or other discrete structures, as a consequence of their implementation within the traditional Turing-machine framework. 


On the other hand, computers whose underlying mechanism of computation is itself continuous are known as \textit{analog computers}\footnote{This reflects the modern, broader usage of the term, which encompasses, for example, the GPAC. Historically, analog computers referred to those devices that perform computations \textit{by analogy}, exploiting the behavior of one physical system to model that of another. Since physical systems are very often modeled by continuous dynamics, these definitions often intersect; for example, the tide-predicting machines of the late 19th century use the continuous motion of gears and pulleys to reproduce the periodic variations of ocean tides, but they are not equivalent: computation by analogy need not be continuous, nor does continuous computation necessarily rely on an analogy between distinct systems.} and they have been used to great effect in many applications for which continuous dynamics naturally occur (see both historical \cite{Care2010} and modern \cite{Molnar2018} \cite{Sun2019} examples).

One of the earliest mathematical models of an analog computer is the General Purpose Analog Computer (GPAC) \cite{Shannon1941}---introduced by Shannon in 1941 as a formal model of the differential analyzer---whose computable functions are characterized in terms of solutions to algebraic differential equations \cite{PourEl1974} \cite{LipshitzRubel1987}. In this context, the relationship between analog and digital computation has been well-studied. For example, the GPAC has been proven (under suitable formulation) to be capable of simulating a Turing machine \cite{Bournez2016Computing}. Modern characterizations of analog computation by polynomial differential equations have further established rigorous connections between continuous-time computation and classical computability theory \cite{Bournez2017Polynomial}\cite{Bournez2017Functions}.

Many physical phenomena, however, are more naturally described by \textit{partial differential equations} (PDEs) rather than ordinary differential equations. If PDEs and their solution operators are admitted as the means of computation, the computational power of such models remains substantially less understood. An important early mathematical model of this kind is the Extended Analog Computer (EAC), introduced by L. A. Rubel in 1993 as an extension of the GPAC, intended, in particular, as an analogy for the brain. Although Rubel conceived of the EAC as a purely mathematical model, Mills and collaborators subsequently developed a physical realization of a version of the EAC, using conductive sheets and other physical components to perform computations through analogous physical processes \cite{Mills2008}. In 2015, Zhu, et al. showed that this physical realization of the EAC, as well, can simulate a Turing machine \cite{Zhu2015}.

Merely by allowing all (including noncomputable) real numbers as inputs, the EAC exceeds the computational power of a Turing machine. Nevertheless, Rubel took great precautions in designing the model to ensure that it was not endowed with excessive computational power, lest it be unphysical. In particular, whether the EAC can compute every analytic function has remained an open question since the model was proposed. Given the model's intended correspondence with physical phenomena, Rubel considered this prospect undesirable since even analytic functions that are noncomputable or otherwise pathological can thereby be computed. We show that the EAC can indeed generate every analytic function: 

\begin{customtheorem}{1}
    For every $d \in \N$, every open set $U \subseteq \R^d$, and every $f \in C^\omega(U, \R)$, the pair $(f, U)$ is EAC-generable. 
\end{customtheorem}

However, we also show that our construction is highly unstable; indeed, no finite amount of precision suffices to determine even whether the decoded set is bounded. 

\begin{customtheorem}{2}
    For every open set $U \subset \R^d$ and $\varepsilon >0$, there exist a bounded open set $V$ and a finite set $F \subseteq \R^d$ such that \[
        V \subseteq U \subseteq \R^d \setminus F
    \] and \[
        |r_V - r_U | < \varepsilon, \quad |r_{\R^d\setminus F}-r_U| < \varepsilon.
    \]
\end{customtheorem}

Thus, while this establishes a strong universality result for the abstract model, it does not imply that such computational power can be reliably realized in a physical implementation, and therefore may not necessarily undermine the original motivation for the EAC as a model of physically meaningful computation.

Like the GPAC, the basic components of the EAC are (continuous) computational units, including adders, multipliers, etc. and also function inversion, differentiation, analytic continuation, limits (in a restricted sense), and the solution of boundary-value problems. A comprehensive description of the EAC can be found in \cite{Rubel1993}, and we include below a complete list of the operations used in our construction. The computational units take real-analytic functions as inputs and generate real-analytic functions, which are arranged on a finite hierarchy of ``levels'' where functions generated at level $N-1$ may be used as inputs at levels $\geq N$. Level $0$ generates fixed arbitrary real numbers $r_1,\dots,r_s\in\R$ (called ``settings''), finitely many independent variables $x_1,\dots,x_m$, and polynomial functions. For a function $f$ generated at level $N$, we may also generate the sets $\{x: f(x) \ge 0\}$ and $\{x: f(x)  > 0\}$ at the half-level $N+\frac12$, and we are permitted to take finite unions, intersections, and projections of these sets\footnote{Strictly speaking, we need only allow sets of the type $\{f \ge 0\}$, since $\{x: f(x) > 0\} = \operatorname{proj}_x\{(x,t):t^2f(x) -1 \ge 0\}$.}. 

Finally, Rubel required that each integer level must obey the following well-posedness condition.
\begin{definition}[EWP]
    At an integer level $N \geq 1$, fix inputs $u_i \in C^\omega(\Omega_i)$, $i=1,\ldots,s$, where $\Omega_i \subseteq \mathbb R^{d_i}$, and an output $(v,\Omega)$, where $\Omega \subseteq \mathbb R^d$ and $v \in C^\omega(\Omega)$; here $d_i$ denotes the number of variables on which $u_i$ depends. We call the level \emph{extremely well-posed} (EWP) if, for every $\epsilon_i\in C^\omega(\mathbb R^{d_i}) \cap\mathcal S(\mathbb R^{d_i})$, $i=1,\ldots,s$ , every compact $K\subseteq\Omega$, every $M\in\mathbb N_0$, and every $\varepsilon>0$, there exist $\delta_1,\ldots,\delta_s>0$ such that,  whenever $|\lambda_i|\leq\delta_i$ for all $i$, the perturbed inputs
    \[
        u_i+\lambda_i\epsilon_i,\qquad i=1,\ldots,s,
    \]
    determine a unique output $(v_\lambda,\Omega_\lambda)$ with $K \subseteq \Omega_\lambda$ satisfying
    \[
        \max_{|\alpha|\leq M} \sup_{x\in K} |D^\alpha(v_\lambda-v)(x)| <\varepsilon.
    \]
\end{definition}
As per Rubel's convention \cite[pp.~44--45]{Rubel1993}, the sets generated at the half-levels are not perturbed, whereas the domains of the functional outputs may be. 

The following is the complete list of operations used in the construction.

\begin{enumerate}[label=(\roman*)]
\item\label{arithmetic}
\textit{Constants, polynomials, and arithmetic.}
Real constants, addition, and multiplication are permitted \cite[p.~42]{Rubel1993}. 

\item\label{booleanPositive}
\textit{Finite unions and intersections.}
Allowed at each half-level \cite[p.~43]{Rubel1993}.

\item\label{elementary}
\textit{Elementary functions.}
The functions $\exp t$ and $\sin t$ on $\R$, and $\tan t$ on
$(-\pi/2,\pi/2)$, are GPAC-generable, hence EAC-generable by
\cite[Theorem~3.1]{Rubel1993}. Explicit defining initial-value problems are
\[
\begin{gathered}
 E'=E,\ E(0)=1;\qquad
 S''=-S,\ S(0)=0,\ S'(0)=1;\\
 T'=1+T^2,\ T(0)=0.
\end{gathered}
\]

\item\label{substitution}
\textit{Composition and evaluation.}
Composition $F(g_1,\ldots,g_n)$ is allowed, provided the substituted arguments belong to the domain of $F$ and the result is analytic \cite[p.~42]{Rubel1993}.

Evaluation of a function at a point $a=(a_1,\ldots,a_n)$ in its domain is a special case; substituting the constant functions $g_i\equiv a_i$ produces the constant function $F(a)$. 

\item\label{restriction}
\textit{Restriction.}
Restriction of a function to a previously generated subset is permitted
\cite[p.~43]{Rubel1993}. 

\item\label{existentialQuantification}
\textit{Projection, existential quantification.}  If $A\subseteq\R^{m+n}$ is generable, so is
\[
 \pi(A) = \{x\in\R^m:\exists y\in\R^n,(x,y)\in A\},
\]
where $\pi : \R^{m+n} \to \R^m$, $\pi(x, y) = x$ is a projection, a permitted half level operation \cite[p.~43]{Rubel1993}. 

\item\label{signs}
\textit{Equations and comparisons.}
The tests $F>0$ and $F\geq0$ on the generated domain of $F$ are allowed
\cite[p.~43]{Rubel1993}. On a common domain,
\[
 \{F=0\}=\{F\geq0\}\cap\{-F\geq0\},\qquad
 \{F<G\}=\{G-F>0\}.
\]

\item\label{integers}
\textit{Basic sets.}
The identities
\[
 \Z=\{t:\sin(\pi t)=0\},\qquad
 \N_0=\Z\cap\{t: t\geq0\},\qquad
 \N=\Z\cap\{t: t>0\}
\]
generate these sets by \ref{signs}, \ref{elementary}, \ref{booleanPositive}.

\item\label{boundaryBox}
\textit{Boundary value problems.}
The construction of solutions to finite systems of PDEs with prescribed boundary conditions and global bounds is permitted \cite[pp.~43--44]{Rubel1993}.
\end{enumerate}

We call a set \textit{EAC-generable} if it can be generated at a finite half-level. We call a function \textit{EAC-generable} if it can be generated at a finite integer level.

\section{Universality of the EAC}


We first establish that every open set $U \subseteq \R^d$ is EAC-generable from a single real setting, and then construct a boundary value problem that recovers an arbitrary analytic function $f$ given a finite number of open sets.

The following method for encoding an infinite binary sequence in a single real parameter is not new; Sieglmann and Sontag previously used such ``Cantor-like'' encodings to represent and retrieve infinite families of Boolean circuits in recurrent neural networks  \cite{SiegelmannSontag1994}. Here, we apply this technique to encode and decode the basis elements of arbitrary open subsets of $\R^d$ through EAC-generable operations.

\begin{lemma}\label{encoder}
    Every open set $U \subseteq \R^d$ is EAC-generable from one real setting. 
\end{lemma}
\begin{proof}
    For $t = (t_0, p_1, q_1, \dots, p_d, q_d) \in \N_0^{2d+1}$, define \[
        B_t = \{ x \in \R^d : -1 < (t_0 + 1)x_i - (p_i-q_i) < 1, \, 1 \le i \le d\}.
    \] 
    Clearly, this is a basis for $\R^d$ in the usual topology. Next, let $\pi : \N_0^2 \to \N_0$ be the Cantor pairing function $\pi(x_1, x_2) = \frac12 (x_1+x_2)(x_1+x_2+1)+x_2$ (a polynomial), and define recursively the polynomial $\pi^{(n)} : \N_0^{n} \to \N_0$: \[
        \pi^{(n)}(x_1, \dots,x_{n}) = \pi(\pi^{(n-1)}(x_1, \dots, x_{n-1}), x_{n}), \quad \pi^{(1)}(x_1) = x_1.
    \]
    Finally, for each $t$, define $b_{1+\pi^{(2d+1)}(t)} := \begin{cases}
        1, & B_t \subseteq U \\
        0, & B_t \nsubseteq U
    \end{cases}$. We encode the sequence $\{b_n\}_{n \ge 1}$ in base $4$: $r_U = \sum_{n=1}^\infty (1 + b_n)4^{-n}$. Indeed, \[
        4^n r_U = \sum_{j=1}^{n-1}(1+b_j)4^{n-j} + (1+b_n) + \sum_{j=n+1}^\infty (1+b_j)4^{n-j},
    \] where $\sum_{j=1}^{n-1}(1+b_j)4^{n-j} = 4k$ for some $k \in \Z$, and \[
        \frac13 = \sum_{m=1}^\infty 4^{-m} \le \sum_{j=n+1}^\infty (1+b_j)4^{n-j} \le 2\sum_{m=1}^\infty 4^{-m} = \frac23.
    \]
    So if $b_n = 1$, then $4^n r_U - 4k = 2 + \sum_{j=n+1}^\infty (1+b_j)4^{n-j} \in [\frac73, \frac83]$.
    Hence, \[
        b_n = 1 \Longleftrightarrow \exists k \in \Z \quad \text{ such that } 2 < 4^n r_U - 4k < 3.
    \]
    Thus, \begin{align*}
        x \in U \Longleftrightarrow \; & \exists t = (t_0, p_1, q_1, \dots, p_d, q_d) \in \N_0^{2d+1} \exists k \in \Z : \\
        & \left[ \bigwedge_{i=1}^d -1 < (t_0 +1)x_i - (p_i-q_i) < 1 \right] \\
        &\quad {}\wedge \left[ 2 < r_U \exp[(1+\pi^{(2d+1)}(t))\log 4] - 4k < 3\right].
    \end{align*}
    Each operation in the above formula is generable by the EAC (i)--(iv) and (vi)--(viii). 
\end{proof}

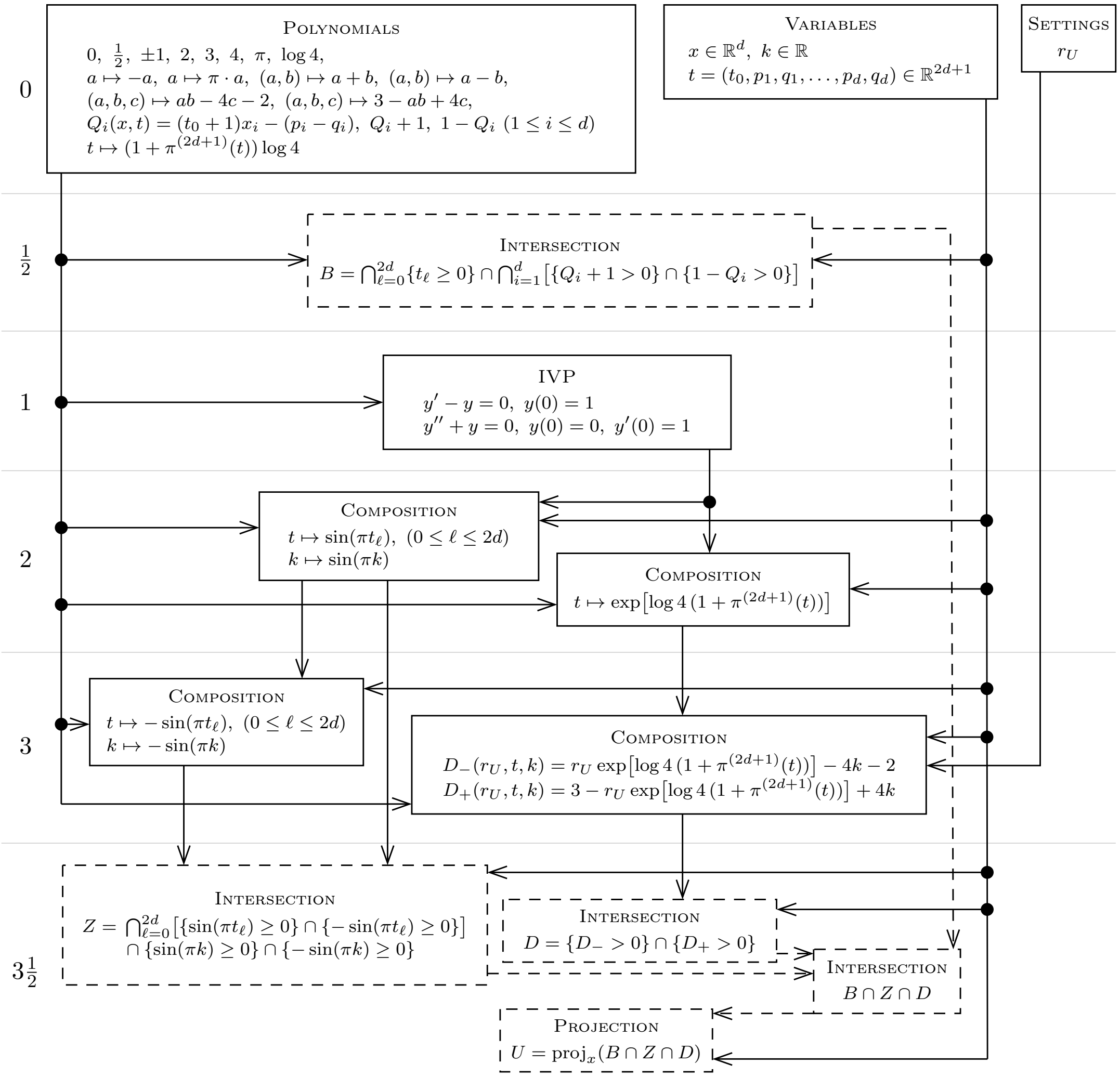
\begin{figure}[!htb]
\centering
    \resizebox{0.88\linewidth}{!}{\begingroup
\setlength{\jot}{0pt}
\newcommand{\encoderboxtext}[2]{%
  \begin{tabular}{@{}c@{}}
    {\fontsize{8.5}{10}\selectfont\scshape #1}\\[1.5pt]
    $#2$
  \end{tabular}%
}
\begin{circuitikz}[
    x=0.022cm, y=-0.022cm,
    font=\fontsize{8}{10}\selectfont,
    boxline/.style={draw=black,line width=0.65pt},
    setbox/.style={boxline,dash pattern=on 5pt off 4pt},
    wire/.style={draw=black,line width=0.65pt},
    signal/.style={wire,-{Straight Barb[length=2.7mm,width=1.9mm]}},
    setwire/.style={signal,dash pattern=on 5pt off 4pt},
    boxtext/.style={inner sep=0pt,align=center},
    level/.style={font=\fontsize{11}{13}\selectfont,inner sep=0pt},
    levelrule/.style={draw=black!20,line width=0.35pt}
]

\foreach \Y in {194.5,291,389,516.5,650.5}
    \draw[levelrule] (42,\Y) -- (824,\Y);
\draw[boxline] (74,62) rectangle (487,180);
\node[boxtext] at (280.5,121) {\encoderboxtext{Polynomials}{\begin{aligned}
 &0,\ \tfrac12,\ \pm1,\ 2,\ 3,\ 4,\ \pi,\ \log 4,\\
 &a\mapsto-a,\ a\mapsto\pi\cdot a,\ (a,b)\mapsto a+b,\ (a,b)\mapsto a-b,\\
 &(a,b,c)\mapsto ab-4c-2,\ (a,b,c)\mapsto 3-ab+4c,\\
 &Q_i(x,t)=(t_0+1)x_i-(p_i-q_i),\ Q_i+1,\ 1-Q_i\ (1\le i\le d)\\
 &t\mapsto (1+\pi^{(2d+1)}(t))\log 4
\end{aligned}}};

\draw[boxline] (507,62) rectangle (741,128);
\node[boxtext] at (624,94) {\encoderboxtext{Variables}{\begin{aligned}
 &x\in\mathbb R^d,\ k\in\mathbb R\\
 &t=(t_0,p_1,q_1,\ldots,p_d,q_d)\in\mathbb R^{2d+1}
\end{aligned}}};

\draw[boxline] (758,62) rectangle (824,109);
\node[boxtext] at (791,85.5) {\encoderboxtext{Settings}{r_U}};

\draw[setbox] (257,209) rectangle (611,274);
\node[boxtext] at (434,241.5) {\encoderboxtext{Intersection}{\textstyle
 B=\bigcap_{\ell=0}^{2d}\{t_\ell\ge0\}
 \cap\bigcap_{i=1}^{d}\bigl[\{Q_i+1>0\}\cap\{1-Q_i>0\}\bigr]}};

\draw[boxline] (310,308) rectangle (554,374);
\node[boxtext] at (432,341) {\encoderboxtext{IVP}{\begin{aligned}
 &y'-y=0,\ y(0)=1\\
 &y''+y=0,\ y(0)=0,\ y'(0)=1
\end{aligned}}};

\draw[boxline] (223,404) rectangle (419,466);
\node[boxtext] at (321,435) {\encoderboxtext{Composition}{\begin{aligned}
 &t\mapsto\sin(\pi t_\ell),\ (0\le\ell\le2d)\\
 &k\mapsto\sin(\pi k)
\end{aligned}}};

\draw[boxline] (432,447) rectangle (637,498);
\node[boxtext] at (534.5,472.5) {\encoderboxtext{Composition}{t\mapsto\exp\bigl[\log 4\,(1+\pi^{(2d+1)}(t))\bigr]}};

\draw[boxline] (104,535) rectangle (296,596);
\node[boxtext] at (200,565.5) {\encoderboxtext{Composition}{\begin{aligned}
 &t\mapsto-\sin(\pi t_\ell),\ (0\le\ell\le2d)\\
 &k\mapsto-\sin(\pi k)
\end{aligned}}};

\draw[boxline] (330,561) rectangle (691,630);
\node[boxtext] at (510.5,595.5) {\encoderboxtext{Composition}{\begin{aligned}
 D_-(r_U,t,k)&=r_U\exp\bigl[\log 4\,(1+\pi^{(2d+1)}(t))\bigr]-4k-2\\
 D_+(r_U,t,k)&=3-r_U\exp\bigl[\log 4\,(1+\pi^{(2d+1)}(t))\bigr]+4k
\end{aligned}}};

\draw[setbox] (85,666) rectangle (383,750);
\node[boxtext] at (234,708) {\encoderboxtext{Intersection}{\begin{aligned}
 Z={}&\textstyle\bigcap_{\ell=0}^{2d}\bigl[\{\sin(\pi t_\ell)\ge0\}
                 \cap\{-\sin(\pi t_\ell)\ge0\}\bigr]\\
 &\cap\{\sin(\pi k)\ge0\}\cap\{-\sin(\pi k)\ge0\}
\end{aligned}}};

\draw[setbox] (394,690) rectangle (586,734);
\node[boxtext] at (490,712) {\encoderboxtext{Intersection}{D=\{D_->0\}\cap\{D_+>0\}}};

\draw[setbox] (612,725) rectangle (715,770);
\node[boxtext] at (663.5,747.5) {\encoderboxtext{Intersection}{B\cap Z\cap D}};

\draw[setbox] (392,767) rectangle (541,811);
\node[boxtext] at (466.5,789) {\encoderboxtext{Projection}{U=\operatorname{proj}_x(B\cap Z\cap D)}};

\node[level] at (59,121) {$0$};
\node[level] at (59,241) {$\frac12$};
\node[level] at (59,341) {$1$};
\node[level] at (59,451) {$2$};
\node[level] at (59,582) {$3$};
\node[level] at (59,741) {$3\frac12$};

\draw[wire] (84,180) -- (84,623);
\draw[signal] (84,241) -- (257,241);   
\draw[signal] (84,341) -- (310,341);   
\draw[signal] (84,429) -- (223,429);   
\draw[signal] (84,483) -- (432,483);   
\draw[signal] (84,567) -- (104,567);   
\draw[signal] (84,623) -- (330,623);   

\draw[wire] (733,128) -- (734,802);
\draw[signal] (733.2,241) -- (611,241); 
\draw[signal] (733.4,424) -- (419,424); 
\draw[signal] (733.5,472) -- (637,472); 
\draw[signal] (733.6,542) -- (296,542); 
\draw[signal] (733.6,576) -- (691,576); 
\draw[signal] (733.8,671) -- (383,671); 
\draw[signal] (733.8,697) -- (586,697); 
\draw[signal] (734,802) -- (541,802);   

\draw[signal] (771,109) -- (771,596) -- (691,596);

\draw[signal] (539,374) -- (539,447); 
\draw[signal] (539,411) -- (419,411); 

\draw[signal] (253,466) -- (253,535); 
\draw[signal] (313,466) -- (313,666); 
\draw[signal] (170,596) -- (170,666); 
\draw[signal] (520,498) -- (520,561); 
\draw[signal] (520,630) -- (520,690); 

\draw[setwire] (611,219) -- (708,219) -- (710,725); 
\draw[setwire] (586,728) -- (612,728);              
\draw[setwire] (383,742) -- (612,742);              
\draw[setwire] (612,770) -- (541,770);              

\foreach \Y in {241,341,429,483,567}
  \node[circ,scale=1.65] at (84,\Y) {};
\foreach \X/\Y in {733.2/241,733.4/424,733.5/472,733.6/542,
                     733.6/576,733.8/671,733.8/697}
  \node[circ,scale=1.65] at (\X,\Y) {};
\node[circ,scale=1.65] at (539,411) {};

\end{circuitikz}
\endgroup}
\caption{Schematic for Lemma \ref{encoder}. The solid lines indicate function outputs, while the dashed lines indicate set outputs.}
    \label{fig:encoderfig}
\end{figure}

\begin{remark}\label{encodingStabilityBound}
    Observe that if we perturb the encoding constant $\tilde r = r_U + \eta$, then $4^n \tilde r = 4^n r_U + 4^n \eta$, so $\tilde b_n = b_n$ whenever $4^n |\eta| < \tfrac{1}{3}$. That is, to preserve the first $n$ digits of the encoding, $n\log_{10}4 + \log_{10}3$ digits of precision suffice. 
\end{remark}

\begin{lemma}\label{decoder}
    Let $U \subseteq \R^d$ be open and let $f\in C^\omega(U, \R)$. Let $\mathbb{D} = \{(y,z) \in \R^2 : y^2 + z^2 < 1\}$ and define the open sets \begin{align*}
        W_1 & = \{(x,y,z) \in U \times \R^2 : y > 0,\, z < yf(x)\}, \\
        W_0 & = \{ (x,y,z) \in U \times \R^2 : y < 0 \text{ or } z > yf(x)\}.
    \end{align*}
    Set $\Gamma_j = W_j \cap (U \times \partial \mathbb{D})$. The boundary value problem \begin{equation}\label{dirichlet}
        u_{yy} + u_{zz} = 0 \text{ on } U \times \mathbb{D}, \quad u|_{\Gamma_1} = 1, \quad u|_{\Gamma_0} = 0, \quad|u| \le 2
    \end{equation}
     has a unique bounded classical solution, which is jointly real-analytic on $U \times \mathbb{D}$ and satisfies \[
        u(x, 0, 0) = \frac{1}{4} + \frac{\arctan{f(x)}}{2\pi}.
    \] Moreover, with $U \times \mathbb{D}$, $\Gamma_j$ fixed, its boundary value box satisfies the EWP condition. 
\end{lemma}
\begin{proof}
    Set $\alpha(x)=\arctan f(x)$. Parameterizing $\partial\mathbb D$ by $(\cos\theta,\sin\theta)$, we see that, for each $x\in U$, the boundary values are $1$ on the arc $-\pi/2<\theta<\alpha(x)$ and $0$ on its complement, apart from the two endpoints $a= (0,-1)$, $b(x) = (\cos \alpha(x), \sin \alpha(x))$. A solution of (\ref{dirichlet}) is given by Poisson's formula on the disk \cite[Theorem~15]{Evans2010}\footnote{Although the boundary datum $g_x=\chi_{(-\pi/2,\alpha(x))}$ is discontinuous at the endpoints $a,b$, no boundary conditions are imposed there. Step 3 of the proof of Theorem 15 applies at every point where $g_x$ is continuous, yielding $u(x,w)\to g_x(\xi)$ as $w\to\xi$ within $\mathbb D$ for every $\xi\in\partial\mathbb D\setminus\{a,b\}$, as required. Whatever values are assigned on the measure zero set $\{a,b\}$ do not affect the Poisson integral.}:
    \[
        \begin{gathered}
        u(x,y,z)=\frac{1}{2\pi} \int_{-\pi/2}^{\alpha(x)} P(y,z,\theta) \,d\theta, \text{ where } P(y,z,\theta) = \frac{1-y^2-z^2} {(\cos\theta-y)^2+(\sin\theta- z)^2}.
        \end{gathered}
    \]

For uniqueness, suppose $u_1,u_2$ are bounded solutions. Fix $x\in U$ and set $v=u_1(x,\cdot)-u_2(x,\cdot)$. Then $v$ is bounded and harmonic on $\mathbb D$, with $v = 0$ on $\partial\mathbb D \setminus \{a, b\}$.

Define
\[
h(p)=\log\frac{2}{|p-a|}+\log\frac{2}{|p-b|} \quad \text{ and } \quad \Omega_r=\mathbb D\setminus (\overline{B(a,r)}\cup\overline{B(b,r)}),
\] and fix $\varepsilon>0$. 

The function $h$ is positive and harmonic on $\mathbb D$, with $h(p)\to\infty$ as $p\to a$ or $p\to b$. Since $v$ is bounded, it follows that $|v|\le\varepsilon h$ on $\partial\Omega_r$ for sufficiently small $r>0$.

Applying the maximum principle to $v-\varepsilon h$ and $-v-\varepsilon h$ yields  $|v(p)|\le\varepsilon h(p)$ for all $p\in\Omega_r$.
For each fixed $p\in\mathbb D$, this holds for all small enough $r$. Letting $\varepsilon\to0$ gives $v(p)=0 \implies u_1 = u_2$. 

    Moreover, the Poisson kernel is jointly real-analytic in $(y,z,\theta)$ on $\mathbb D\times\mathbb R$, and $\alpha$ is real-analytic on $U$. Thus $u$ is jointly real-analytic on
    $U\times\mathbb D$. Evaluating at $(y,z)=(0,0)$ yields
    \[
        u(x,0,0) =\frac{1}{2\pi} \int_{-\pi/2}^{\alpha(x)}d\theta =\frac14+\frac{\arctan f(x)}{2\pi}.
    \]
    Finally, we prove the EWP property. The inputs are the constants $0, 1$. Let $\epsilon_0, \epsilon_1 \in \C^\omega(\mathbb R^{d+2}) \cap\mathcal S(\mathbb R^{d+2})$ and fix a compact set $K\subseteq U\times\mathbb D$, $M\in\mathbb N_0$, and $\varepsilon>0$.

    For $\lambda=(\lambda_0,\lambda_1)$, consider the perturbed problem \[
    (u_\lambda)_{yy}+(u_\lambda)_{zz}=0 \text{ on }U\times\mathbb D, \quad u_\lambda|_{\Gamma_1}=1+\lambda_1\epsilon_1, \quad u_\lambda|_{\Gamma_0}=\lambda_0\epsilon_0, \quad  |u_\lambda|\leq2.
    \]
Its solution is 
\begin{align*}
u_\lambda(x,y,z) =\, & \frac{1}{2\pi} \int_{-\pi/2}^{\alpha(x)} P(y,z,\theta) \bigl(1+\lambda_1\epsilon_1(x,\cos\theta,\sin\theta)\bigr) \,d\theta\\ 
& \quad + \frac{\lambda_0}{2\pi} \int_{\alpha(x)}^{3\pi/2} P(y,z,\theta) \epsilon_0(x,\cos\theta,\sin\theta) \,d\theta.
\end{align*}
As before, the Poisson integral gives the unique bounded harmonic solution with the prescribed boundary values, and joint real-analyticity follows from the real-analyticity of the integrands and the integration limits.
Since $\epsilon_0, \epsilon_1$ are bounded, set \[
    B_j = \sup_{\R^{d+2}}|\epsilon_j(x,y,z)| < \infty, \quad j = 0,1.
\]
Choosing $\delta_j > 0$ such that $\delta_jB_j \le 1$, we have $|1 + \lambda_1\epsilon_1| \le 1 + |\lambda_1|B_1 \le 2$ on $\Gamma_1$ and $|\lambda_0\epsilon_0|\le |\lambda_0|B_0 \le 1 < 2$ on $\Gamma_0$. Now since $P(y,z,\theta) > 0$, $\frac{1}{2\pi}\int_{-\frac\pi2}^{\frac{3\pi}{2}}P(y,z,\theta)d\theta = 1$ for every $(y,z) \in \D$, we have \[
    |u_\lambda(x,y,z)| \le \frac{2}{2\pi}\int_{-\frac\pi2}^{\frac{3\pi}{2}} P(y,z,\theta) d\theta = 2. 
\]

Write \begin{align*}
    u_\lambda - u &= \frac{\lambda_0}{2\pi} \int_{\alpha(x)}^{3\pi/2} P(y,z,\theta) \epsilon_0(x,\cos\theta,\sin\theta)\,d\theta +  \frac{\lambda_1}{2\pi} \int_{-\pi/2}^{\alpha(x)} P(y,z,\theta) \epsilon_1(x,\cos\theta,\sin\theta)\,d\theta \\
    & =: \lambda_0v_0+\lambda_1v_1. 
\end{align*}
Since $P, \epsilon_j, \, \alpha(x)$ are all real-analytic, $v_0,v_1$ are jointly real-analytic on $U \times \D$. As such, for every multi-index $\beta\in\mathbb N_0^{d+2}$ with $|\beta|\le M$, the derivatives $D^\beta v_j$ are continuous and hence bounded on the compact set $K$. In particular,
\[
C_j=\max_{|\beta|\le M} \sup_{(x,y,z)\in K}|D^\beta v_j(x,y,z)| <\infty , \qquad j=0,1. 
\]
Thus, \begin{align*}
    \max_{|\beta| \le M}\sup_{K}|D^\beta(u_\lambda - u)| &\le |\lambda_0|\max_{|\beta| \le M}\sup_{K}|D^\beta v_0|+|\lambda_1|\max_{|\beta| \le M}\sup_{K}|D^\beta v_1|\\
    & = |\lambda_0|C_0 + |\lambda_1|C_1.
\end{align*}
Choosing $0<\delta_j\leq \min\left\{\frac{1}{1+B_j},
\frac{\varepsilon}{4(1+C_j)}\right\}$, we conclude that the perturbed problem has a unique solution for all $|\lambda_j|\leq\delta_j$, so the EWP property holds. 

\end{proof}

\begin{theorem}\label{mainthm}
    For every $d \in \N$, every open set $U \subseteq \R^d$, and every $f \in C^\omega(U, \R)$, the pair $(f, U)$ is EAC-generable. 
\end{theorem}
\begin{proof}
    If $U = \emptyset$, generate the set $\{ x \in \R^d : -1>0\} = \emptyset$; restricting the zero polynomial to this set yields the unique function $\emptyset \to \R$. Hence assume $U \neq \emptyset$. 
    
    Lemma \ref{encoder} generates the open sets $W_0, W_1$ supplied to Lemma \ref{decoder} (open since $f$ is continuous), and $U \times \mathbb{D}$ from finitely many constants. Intersecting $W_j$ with $\{(x, y, z) : y^2 + z^2 -1 = 0 \}$ yields $\Gamma_j$ at a finite half level. 

    We construct the boundary value box (\ref{dirichlet}). Lemma \ref{decoder} proves existence, uniqueness, analyticity, and EWP of its output. By \ref{substitution}, the EAC generates $h(x) = u(x, 0, 0) \in (0, \frac{1}{2})$, and thereby \[
        f(x) = \tan\left( 2\pi h(x) - \frac{\pi}{2}\right).
    \] 
\end{proof}

\begin{figure}[!htb]
    \centering
    \resizebox{\linewidth}{!}{

\begingroup
\setlength{\jot}{0pt}
\newcommand{\constructionboxtext}[2]{%
  \begin{tabular}{@{}c@{}}
    {\fontsize{8.5}{10}\selectfont\scshape #1}\\[1.5pt]
    $#2$
  \end{tabular}%
}
\begin{circuitikz}[
    x=0.022cm, y=-0.022cm,
    font=\fontsize{8}{10}\selectfont,
    boxline/.style={draw=black,line width=0.65pt},
    setbox/.style={boxline,dash pattern=on 5pt off 4pt},
    encoderbox/.style={boxline,fill=black!3,rounded corners=1.2pt},
    portlabel/.style={font=\fontsize{8}{10}\selectfont,inner sep=0pt},
    wire/.style={draw=black,line width=0.65pt},
    signal/.style={wire,-{Straight Barb[length=2.7mm,width=1.9mm]}},
    setwire/.style={signal,dash pattern=on 5pt off 4pt},
    boxtext/.style={inner sep=0pt,align=center},
    level/.style={font=\fontsize{11}{13}\selectfont,inner sep=0pt},
    levelrule/.style={draw=black!20,line width=0.35pt}
]

\foreach \Y in {139,223,307}
    \draw[levelrule] (35,\Y) -- (605,\Y);
\foreach \Y in {405,489,573}
    \draw[levelrule] (35,\Y) -- (780,\Y);

\draw[boxline] (78,40) rectangle (355,122);
\node[boxtext] at (216.5,81) {\constructionboxtext{Polynomials}{\begin{aligned}
 &0,\ 1,\ 2,\ \pi,\ \tfrac{\pi}{2},\ a\mapsto 1+a^2,\ a\mapsto 2\pi a-\tfrac{\pi}{2},\\
 &(a,b)\mapsto a^2+b^2-1,\ (a,b)\mapsto 1-a^2-b^2,\\
 &(a,b)\mapsto a+b,\ g(x)=(x,0,0)
\end{aligned}}};

\draw[boxline] (375,40) rectangle (455,104);
\node[boxtext] at (415,72) {\constructionboxtext{Variables}{\begin{gathered}
 x\in\mathbb R^d,\\ y,z\in\mathbb R
\end{gathered}}};

\draw[boxline] (462,40) rectangle (592,90);
\node[boxtext] at (527,65) {\constructionboxtext{Settings}{r_{W_0},\ r_{W_1},\ r_{U\times\mathcal D}}};

\draw[encoderbox] (617,40) rectangle (757,388);
\node[boxtext] at (687,214) {\constructionboxtext{Open set decoder}{\text{(see fig.~1)}}};
\node[portlabel,anchor=west] at (627,356) {$W_0,\ W_1$};
\node[portlabel] at (687,372) {$U\times\mathcal D$};

\draw[boxline] (130,156) rectangle (290,206);
\node[boxtext] at (210,181) {\constructionboxtext{IVP}{y'=1+y^2,\quad y(0)=0}};

\draw[boxline] (130,240) rectangle (290,290);
\node[boxtext] at (210,265) {\constructionboxtext{Composition}{a\mapsto\tan\left(2\pi a-\frac{\pi}{2}\right)}};

\draw[setbox] (130,324) rectangle (365,388);
\node[boxtext] at (247.5,356) {\constructionboxtext{Sets}{\begin{aligned}
 D_+&=\{(x, y,z):y^2+z^2-1\ge0\},\\
 D_-&=\{(x, y,z):1-y^2-z^2\ge0\}
\end{aligned}}};

\draw[setbox] (390,324) rectangle (585,388);
\node[boxtext] at (487.5,356) {\constructionboxtext{Intersection}{\begin{aligned}
 \Gamma_0&=W_0\cap(D_+\cap D_-),\\
 \Gamma_1&=W_1\cap(D_+\cap D_-)
\end{aligned}}};

\draw[boxline] (130,422) rectangle (525,472);
\node[boxtext] at (327.5,447) {\constructionboxtext{BVP}{u_{yy}+u_{zz}=0\ \text{on }U\times\mathcal D,\quad u|_{\Gamma_0}=0,\quad u|_{\Gamma_1}=1,\quad |u|\le2}};

\draw[boxline] (130,506) rectangle (290,556);
\node[boxtext] at (210,531) {\constructionboxtext{Composition}{u \circ g=u(x,0,0)}};

\draw[boxline] (130,590) rectangle (315,640);
\node[boxtext] at (222.5,615) {\constructionboxtext{Composition}{f(x)=\tan\left[2\pi u(x,0,0)-\frac{\pi}{2}\right]}};

\node[level] at (53,81) {$0$};
\node[level] at (53,181) {$1$};
\node[level] at (53,265) {$2$};
\node[level] at (53,356) {$3\frac12$};
\node[level] at (53,447) {$4$};
\node[level] at (53,531) {$5$};
\node[level] at (53,615) {$6$};

\draw[wire] (93,122) -- (93,531);
\draw[signal] (93,181) -- (130,181); 
\draw[signal] (93,265) -- (130,265); 
\draw[signal] (93,356) -- (130,356); 
\draw[signal] (93,447) -- (130,447); 
\draw[signal] (93,531) -- (130,531); 

\draw[signal] (592,65) -- (617,65); 
\draw[signal] (375,104) -- (375,422); 

\draw[signal] (210,206) -- (210,240); 
\draw[signal] (290,265) -- (602,265) -- (602,615) -- (315,615);
\draw[signal] (210,472) -- (210,506); 
\draw[signal] (210,556) -- (210,590); 

\draw[setwire] (365,371) -- (390,371); 
\draw[setwire] (617,356) -- (585,356); 
\draw[setwire] (438,388) -- (438,422); 
\draw[setwire] (468,388) -- (468,422); 
\draw[setwire] (687,388) -- (687,447) -- (525,447);

\foreach \Y in {181,265,356,447}
    \node[circ,scale=1.65] at (93,\Y) {};
\end{circuitikz}
\endgroup}
    \caption{Schematic for Theorem \ref{mainthm}.}
    \label{fig:decoder}
\end{figure}
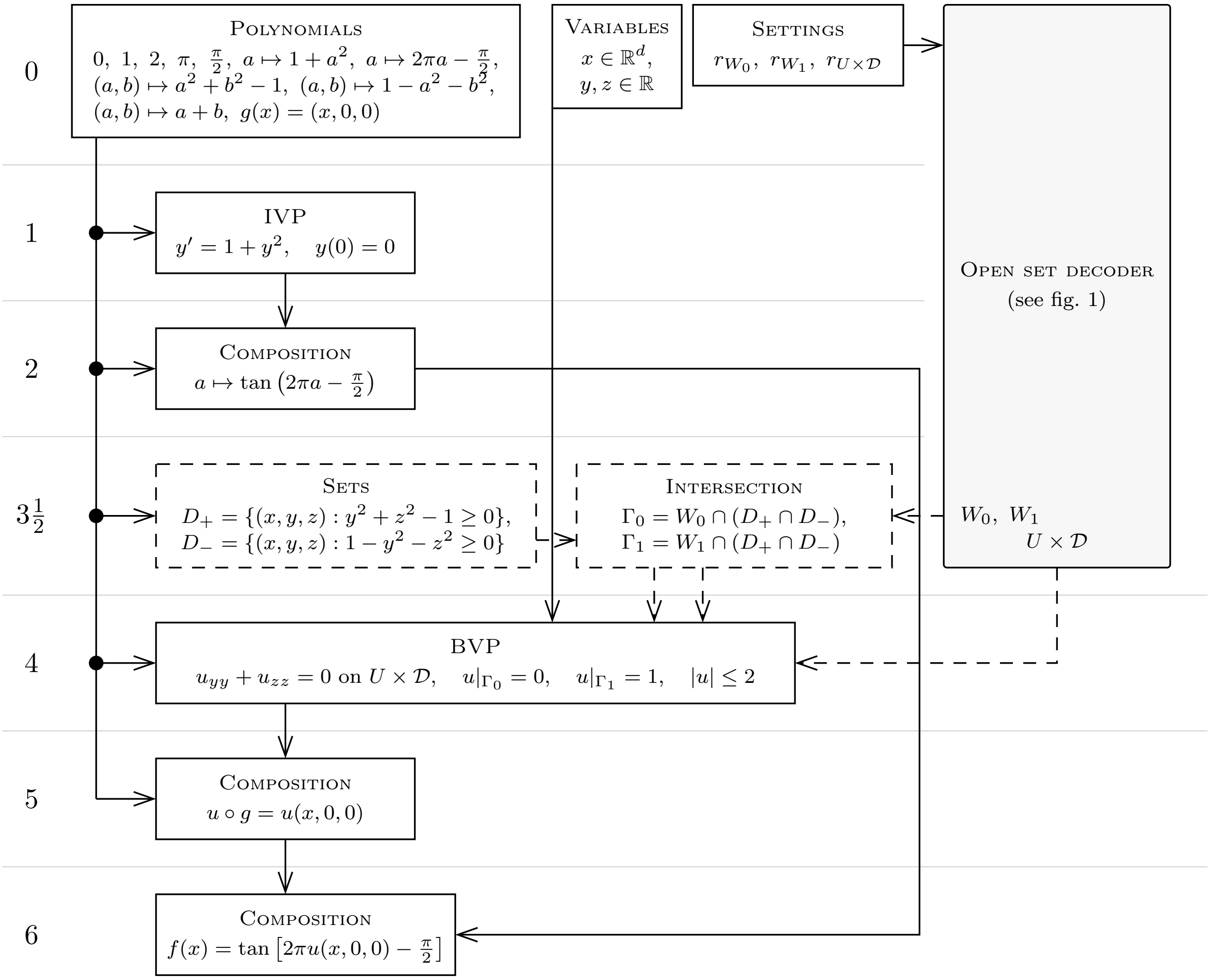

\section{Stability Estimates}

The EWP requirement guarantees some form of stability on the integer levels. Indeed, the proof of Lemma \ref{decoder} yields a quantitative form of the EWP condition: for every compact $K\subset U\times D$, $M\in\mathbb N_0$, and every admissible $\epsilon_0, \epsilon_1$ there exists $C_{K,M,\epsilon_0,\epsilon_1}>0$ such that
\[
\|u_\lambda-u\|_{C^M(K)}\le C_{K,M,\epsilon_0, \epsilon_1}(|\lambda_0|+|\lambda_1|).
\]
Thus, with the domain and boundary sets fixed, the boundary-value problem is locally Lipschitz continuous with respect to perturbations of its boundary data.

There is no such well-posedness condition on the half-levels; to this end, Rubel commented on the aforementioned work of Siegelmann and Sontag showing that infinite sequences of discrete information could be encoded into real-valued parameters and subsequently decoded to perform computations. He writes: ``Essentially, there is some [exotic] real number that does any preset job. \dots This produces lots of pathological examples, and a badly distorted theory of functions. \dots After about five years, I still can't prove that the EAC cannot generate ALL analytic functions.'' \cite{MillsEtAl2006}.

Indeed, access to even one suitably chosen real number at arbitrarily high finite precision can, in principle, enable computation beyond the Turing limit \cite{SiegelmannSontag1992}. It was later shown that in the presence of Gaussian noise, no recurrent analog neural network exceeds the computability of a Turing machine \cite{MaassSontag1999}. To wit, in our construction, not only does the encoding require exponentially increasing precision as noted in Remark \ref{encodingStabilityBound}, but even the boundedness of the decoded set cannot be determined from any finite amount of precision. 

\begin{theorem} 
    For every open set $U \subset \R^d$ and $\varepsilon >0$, there exist a bounded open set $V$ and a finite set $F \subseteq \R^d$ such that \[
        V \subseteq U \subseteq \R^d \setminus F
    \] and \[
        |r_V - r_U | < \varepsilon, \quad |r_{\R^d\setminus F}-r_U| < \varepsilon.
    \]
\end{theorem}
\begin{proof}
    We may write \[
        r_U = \sum_{n=1}^\infty (1 + \chi_{B_n \subseteq U})4^{-n}.
    \]
    Fix an open set $U \subseteq \R^d$ and $\varepsilon > 0$. Choose $N$ such that $\frac{4^{-N}}{3}<\varepsilon$. 
    
    Since the $B_1, \dots, B_N$ are bounded, choose $R > 0$ such that $\bigcup_{n=1}^N B_n \subseteq (-R, R)^d$, and set $V := U \cap (-R, R)^d$. Then $V$ is bounded and open with $V \subseteq U$, and $B_n \subseteq V \Longleftrightarrow B_n \subseteq U$ for all $1 \le n \le N$. 

    Next, define \[
        F := \{ x_n \in B_n \setminus U : 1 \le n \le N, B_n \nsubseteq U \},
    \] where one $x_n$ is chosen for each such $n$. 
    Thus the finite set $F$ satisfies both $U \subseteq \R^d \setminus F$ and $B_n \subseteq \R^d \setminus F \Longleftrightarrow B_n \subseteq U$ for all $1 \le n \le N$. That is, $r_V$ and $r_{\R^d\setminus F}$ agree in the first $N$ digits, so \[
        |r_V-r_U|, \, |r_{\R^d \setminus F} - r_U| \le \sum_{n = N+1}^\infty 4^{-n} < \varepsilon.
    \]
\end{proof}

\begin{corollary}
    If the $r_U$ are equipped with the usual subspace topology of $\R$, and the open sets $U$ are equipped with the topology induced by $(U,V) \mapsto d(\R^d \setminus U, \R^d \setminus V) $, where $d(U, V)$ is the extended Hausdorff distance, then the map $r_U \mapsto U$ is nowhere continuous.
\end{corollary}
\begin{proof}
    Fix an open set $U \subseteq \R^d$ and let $V, F$ be the sets from above. Since $\R^d \setminus V$ is unbounded and $F$ is finite, $d(\R^d \setminus V, F) = \infty$. Suppose the map $r_U \mapsto U$ were continuous at $r_U$. Then for some $\varepsilon > 0$, every $r_W$ with $|r_W - r_U| < \varepsilon$ would satisfy \[
        d(\R^d \setminus W, \R^d \setminus U) < 1.
    \]
    But then \[
        d(\R^d \setminus V, F) \le d(\R^d \setminus V, \R^d \setminus U) + d(\R^d \setminus U, F) < 2,
    \]a contradiction. 
\end{proof}

\section*{Acknowledgments}
    This material is based upon work supported by the Air Force Office of Scientific Research under award number FA9550-25-C-B010 in the amount of \$134,400.

    We would like to thank Mihaela Ifrim for her useful conversations. 


\bibliographystyle{elsarticle-num}
\bibliography{refs}

\end{document}